%% file: main.tex
\documentclass[conference]{IEEEtran}
\IEEEoverridecommandlockouts
\usepackage{cite}
\usepackage{amsmath,amssymb,amsfonts}
\usepackage{bm}
\usepackage{mathrsfs}
\usepackage{algorithmic}
\usepackage{graphicx}
\usepackage{textcomp}
\usepackage{xcolor}
\usepackage{tikz, pgfplots}
\pgfplotsset{compat=1.18}
\usepackage{enumitem}
\usepackage{tikz,tikz-cd}

\newtheorem{prop}{Proposition}
\newcommand{\checkop}{\mathbin{\boxplus}}
\DeclareMathOperator{\ev}{ev}
\DeclareMathOperator{\sgn}{sgn}

\def\BibTeX{{\rm B\kern-.05em{\sc i\kern-.025em b}\kern-.08em
    T\kern-.1667em\lower.7ex\hbox{E}\kern-.125emX}}

\begin{document}

\title{Fast Polar Decoding: An Algebraic Approach \\
\thanks{This research was supported in part by the U.S. Department of Commerce’s National Telecommunications and Information Administration (NTIA) under the Public Wireless Supply Chain Innovation Fund Grant Program (Award 24-60-IF2415: ASPEN - Advanced Signal Processing Enhancement for Next-Generation Open Radio Units), administered by the National Institute of Standards and Technology.}
}

\author{
\IEEEauthorblockN{Leopold Bertholet, Hanah Goetz, Angela Wroblewski, Matthew Robinson}
\IEEEauthorblockA{\textit{Rampart Communications}, Linthicum Heights, MD, USA \\
\{lbertholet, hgoetz, angie, matt\}@rampartcommunications.com}
}

\maketitle

\begin{abstract}
Successive cancellation (SC) and successive cancellation list (SCL) are the canonical decoders for polar codes but suffer from high latency. As a result, a wide array of simplified decoders for polar codes has been developed. These fast decoders replace nodes in the SC/SCL decoding tree with more efficient decoders. In this work, we present an entirely new algebraic formulation for polar codes in terms of Boolean equations. We find this new approach to be particularly well suited to the analysis of simplified polar decoding nodes. Specifically, we write codewords as multivariate polynomials and show that each polar code can be defined by a Boolean function that identifies the zeros of these polynomials. Using our framework, we identify three nodes for simplified decoding, which we term Type A, Type B, and Type C. The fast decoders for these nodes achieve overall latency reductions of up to 31\% relative to the SC decoder, with negligible loss in block error rate.
\end{abstract}



\section{Introduction}

Polar codes were first introduced by Arikan and provably achieve the symmetric capacity of binary-input discrete memoryless channels  \cite{arikan2009channel}. These codes are primarily decoded via successive cancellation (SC) and SC list (SCL) decoding \cite{tal2015list}. Despite the adoption of polar codes in the 5G New Radio (NR) control channel \cite{etsi_ts_138212_v19_4_0}, the high latency of decoding remains a challenge for real-time implementation \cite{alamdar2011simplified}. One of the primary research areas aimed at mitigating this problem is the identification of equivalent constituent codes within the SC decoding tree. These special nodes are decoded with dedicated fast decoders rather than the generic SC algorithm, reducing complexity.

The first simplified nodes identified were the rate-zero and rate-one nodes \cite{alamdar2011simplified}, followed by the repetition (Rep) and single parity check (SPC) nodes \cite{sarkis2014fast}. Further research established several more node types \cite{hanif2017fast}, along with node mergers, which optimize combinations of special nodes \cite{ercan2019operation}. Generalized versions of Rep and SPC nodes were introduced in \cite{condo2018generalized}, while more recent contributions have outlined general node types whose decoders can be applied to a wide range of frozen sets \cite{zheng2021threshold, lu2023fast}.

A parallel development is the use of algebraic tools to analyze polar codes. Similar to Reed-Muller codes, polar codes can be expressed as evaluation codes, where codewords are generated by evaluating polynomials at every input in a domain \cite{bardet2016algebraic}. This framework can inform the analysis of code automorphism groups and weight distributions.

In this work, we introduce two new algebraic descriptions of polar codes. First, we express polar codes as polynomial rings in Section \ref{sec:poly_codes}. Second, we formulate polar codes as Boolean functions in Section \ref{sec:boolean_subsec}. After deriving properties of these new approaches in Section \ref{sec:alg_results}, we apply the results to existing node types from literature in Section \ref{sec:existing_nodes}. In Section \ref{sec:new_nodes}, we use the Boolean approach to identify new constituent codes, which we analyze in Section \ref{sec:numerical_results}.


\section{Preliminaries}

\subsection{Notation}

We denote vectors and matrices with boldface. The $i^\text{th}$ entry of $\mathbf{v}$ is written as $v_i$ or $\mathbf{v}[i]$. Entries $i$ through $j$ of $\mathbf{v}$ are denoted by $\mathbf{v}[i:j]$. All indexing is zero-based. We write $\mathbb{F}_2$ for the finite field of size two. Element-wise vector multiplication is denoted by $\odot$. Polynomials are represented with a tilde, e.g., $\tilde{v}$.

When working with Boolean functions, we use capital letters for inputs and outputs (e.g., $X_k$, $F$) to distinguish them from other functions. We will always represent logical {\sc or} and {\sc and} with $+$ and $\cdot$ respectively. To denote addition over $\mathbb{F}_2$ ({\sc xor}), we use  $\oplus$. The logical negation of $X$ is $X'$. Logical {\sc true} and {\sc false} are represented by $1$ and $0$, respectively. Thus, in this paper, $1+1=1$ whereas $1 \oplus 1 = 0$.

We define $m=\log_2 n$ whenever a power of two $n$ is defined. We adopt a flipped convention for the binary expansion of an integer $\rho: \mathbb{Z}_n \to \mathbb{F}_2^m$. This matches how entries of polar codewords are ordered. Specifically, $\rho(i) = (\rho_0(i), \ldots, \rho_{m-1}(i))$, where the $k^\text{th}$ bit is $\rho_k(i) = 1 - \left\lfloor i/2^k \right\rfloor \bmod 2$. The map for binary expansions back to integers is given by $\rho^{-1}:\mathbb{F}_2^m \to \mathbb{Z}_n$.

\subsection{Polar Codes}

For block size $n=2^m$, the polar encoder matrix is given by
\begin{align*}
    \mathbf{G}_n = \mathbf{G}_2^{\otimes m}, \quad\text{where}\quad \mathbf{G}_2 = \begin{pmatrix}
        1 & 0 \\ 1 & 1
    \end{pmatrix}
\end{align*}
and $\otimes$ represents the Kronecker product. We denote the number of message bits by $k$, so the rate is $r=k/n$. The inputs to $\mathbf{G}$ can be treated as bit channels which polarize to become very reliable or unreliable. As a result, a polar code is defined by an information set $\mathcal{A} \subseteq \{0, \ldots, n-1\}$ with $|\mathcal{A}|=k$ defining the bit channels used to send message bits. The frozen set $\mathcal{F} = \mathcal{A}^c$ contains indices of the input which are set to 0. We denote by $\mathbf{a}\in\mathbb{F}_2^n$ the information set vector which is 1 at indices in $\mathcal{A}$ and 0 otherwise, and set $\mathbf{f} = \mathbf{1}-\mathbf{a}$. As such, for a given $\mathcal{A}$, the set of codewords is $\mathscr{C} = \{(\mathbf{a} \odot \mathbf{v})\mathbf{G} \mid \mathbf{v} \in \mathbb{F}_2^n\}$.

We now provide an overview of SC decoding using notation similar to \cite{alamdar2011simplified}. The input to the decoder is a length-$n$ log-likelihood ratio (LLR) vector. SC can then be pictured as a binary tree traversal algorithm, as in Figure \ref{fig:binary_tree_full}. The root node is the input to the decoder. An internal node $a$ at height $\ell$ takes in an LLR vector $\boldsymbol{\alpha}$ of length $n_{\ell}=2^{\ell}$. Using $\boldsymbol{\alpha}_1,\boldsymbol{\alpha}_2$ to denote the two halves of $\boldsymbol{\alpha}$, $a$ passes soft information $\boldsymbol{\alpha}^{\text{L}} = \boldsymbol{\alpha}_1 \checkop \boldsymbol{\alpha}_2$ to its left child, where $\checkop$ denotes the check operation
\begin{align*}
    x \checkop y = \sgn(x) \sgn(y) \min\{|x|,|y|\}.
\end{align*}
The left child returns a hard-decided vector $\boldsymbol{\beta}^{\text{L}} \in \mathbb{F}_2^{n_{\ell}/2}$, which is used to obtain $ \boldsymbol{\alpha}^{\text{R}} = \boldsymbol{\alpha}_2 + (\mathbf{1} - 2\boldsymbol{\beta}^{\text{L}})\odot\boldsymbol{\alpha}_1$, the soft input to $a$'s right child. Once $a$ has hard decisions $\boldsymbol{\beta}^{\text{L}}, \boldsymbol{\beta}^{\text{R}}$ it outputs $\boldsymbol{\beta} = (\boldsymbol{\beta}^{\text{L}} \oplus \boldsymbol{\beta}^{\text{R}}, \boldsymbol{\beta}^{\text{R}})$. Frozen leaf nodes always return 0, while unfrozen leaf nodes take a hard decision, denoted by $h$.

As such, a given SC node takes in an LLR vector $\boldsymbol{\alpha}$ and outputs a hard decision $\boldsymbol{\beta}$. The study of simplified polar decoders consists of replacing a node $a$ in the SC tree with a more efficient decoder. We provide an overview of existing simplified nodes in Section \ref{sec:existing_nodes}. The technique can be extended to SCL, where multiple possible decoding branches are maintained. However, we focus on SC in this work.

\input{binary_tree_full}


\section{The Boolean Method}\label{sec:boolean_method}

\subsection{Polar Codes as Evaluation Codes} \label{sec:eval_codes}

In this section, we review the existing formulation of polar codes as polynomial evaluation codes \cite{bardet2016algebraic}. Specifically, the quotient ring
\begin{align*}
    \mathcal{R}_m = \mathbb{F}_2[x_0,\ldots,x_{m-1}]/(x_k^2 \oplus x_k)_{k=0}^{m-1}
\end{align*}
consists of binary-coefficient multivariate polynomials in $m$ variables. The individual degree of each variable in a term is at most one. Thus, each polynomial has $n=2^m$ coefficients. We define a map $\varphi:\mathbb{F}_2^n \to \mathcal{R}_m$ from vectors to polynomials which assigns vector entry $v_i$ to a polynomial coefficient based on the binary expansion of $i$. The polynomial corresponding to $\mathbf{v}$ is denoted by $\tilde{v}$ and is given by
\begin{align}
    \varphi(\mathbf{v})=\tilde{v}(x_0, \ldots, x_{m-1}) = \bigoplus_{i=0}^{n-1}v_ix_0^{\rho_0(i)}\ldots x_{m-1}^{\rho_{m-1}(i)}. \label{eq:polynomial_def}
\end{align}

\noindent A given polar code can then be expressed as an evaluation code, where codewords are obtained by evaluating polynomials in $\mathcal{R}_m$ at every possible input. Let $\ev:\mathcal{R}_m \to \mathbb{F}_2^n$ be the evaluation map given by $\ev(\tilde{v})_i = \tilde{v}(\rho(i))$. We can then write the polar encoder matrix $\mathbf{G}$ as an evaluation map \cite{bardet2016algebraic}: $\mathbf{v}\mathbf{G} = \ev(\tilde{v})$, or
\begin{equation}
    \mathbf{G} = \ev \circ \varphi. \label{eq:G_is_eval}
\end{equation}

A polar code $\mathscr{C}$ with information set $\mathcal{A}$ is generated by the basis vectors $\{\mathbf{e}^{(i)}\mathbf{G}\}_{i \in \mathcal{A}}$, where $\mathbf{e}^{(i)}$ denotes the $i^{\text{th}}$ canonical Euclidean basis vector. By \eqref{eq:polynomial_def}, $\mathbf{e}^{(i)}$ corresponds to a monomial with a single term: $\tilde{e}^{(i)}=x_0^{\rho_0(i)}\ldots x_{m-1}^{\rho_{m-1}(i)}$. Thus, a basis for $\mathscr{C}$ is obtained by evaluating the monomials in $\{\tilde{e}^{(i)}\}_{i \in \mathcal{A}}$.

\subsection{Polar Codewords as Polynomials} \label{sec:poly_codes}

We now propose a first new formulation of polar codes using polynomials, related to Section \ref{sec:eval_codes}. We will express codewords, rather than inputs to $\mathbf{G}$, as polynomials in $\mathcal{R}_m$. The polar code $\mathscr{C} \subseteq \mathbb{F}_2^n$ is identified with the set of polynomials $\tilde{\mathscr{C}} \subseteq \mathcal{R}_m$ given by
\begin{equation}
    \tilde{\mathscr{C}} = \{\varphi(\mathbf{c}) \mid \mathbf{c} \in \mathscr{C}\} = \varphi(\mathscr{C}). \label{eq:tilde_C_def}
\end{equation}
This approach is justified by the following proposition:

\begin{prop} \label{prop:gen_check}
    Let $\tilde{\mathscr{C}}$ be a polar code as in \eqref{eq:tilde_C_def}. Then there exist a generator polynomial $\tilde{g} \in \mathcal{R}_m$ and a check polynomial $\tilde{h} \in \mathcal{R}_m$ such that
    \begin{enumerate}[label={(\roman*)}, itemindent=1em]
    \item \label{prop:g} $\tilde{\mathscr{C}} = \{\tilde{g}\tilde{q} \mid \tilde{q} \in \mathcal{R}_m \}$, and
    \item \label{prop:h} $\tilde{\mathscr{C}} = \{\tilde{c} \in \mathcal{R}_m \mid \tilde{h}\tilde{c} = 0 \}$.
\end{enumerate}
\end{prop}
\textit{Proof.} See the Appendix.
 
\subsection{Polar Codes as Boolean Functions}\label{sec:boolean_subsec}

Using the polynomial description in Section \ref{sec:poly_codes}, we introduce a second new formulation of polar codes, based on Boolean algebra. The set of Boolean functions in $m$ variables is denoted by $\mathcal{B}_m = \{f:\mathbb{F}_2^m\to \mathbb{F}\}$. We can treat a binary vector $\mathbf{v}\in\mathbb{F}_2^n$ as a Boolean function in $\mathcal{B}_m$ by interpreting its entries as a truth table. The Boolean function associated with $\mathbf{v}$ is denoted by $V(X_0, \ldots, X_{m-1})$ and is defined by
\begin{align}
    V(\mathbf{x}) = \mathbf{v}[\rho^{-1}(\mathbf{x})] \text{ for } \mathbf{x} \in \mathbb{F}_2^m. \label{eq:vec_to_bool}
\end{align}

Given a code $\mathscr{C} \subseteq \mathbb{F}_2^n$, we let $Z[\mathscr{C}] \in \mathcal{B}_m$ denote the Boolean function which is \textsc{true} for inputs that are zeros of all codeword polynomials: for $\mathbf{x} \in \mathbb{F}_2^m$,
\begin{align*}
    Z[\mathscr{C}](\mathbf{x}) = 1 \quad\text{iff}\quad \tilde{c}(\mathbf{x}) = 0 \;\forall \tilde{c} \in \tilde{\mathscr{C}}.
\end{align*}
Notably, a polar code $\mathscr{C}$ is uniquely determined by $Z[\mathscr{C}]$, which the following proposition shows.

\begin{prop} \label{prop:Z_C}
    Let $\mathscr{C}$ be a polar code with frozen set vector $\mathbf{f}$, and let $F$ be the Boolean function associated with $\mathbf{f}$ as in \eqref{eq:vec_to_bool}. Then $Z[\mathscr{C}]=F$. 
\end{prop}
\textit{Proof.} See the Appendix.

Thus, we can think of the frozen set of a polar code as identifying the zeros of codeword polynomials. We denote by $\mathscr{C}_F$ the polar code whose Boolean equation is $F = Z[\mathscr{C}_F]$. Since $F$ encodes the frozen set as a Boolean function, it captures all parity conditions that the polar code must satisfy. Using sum of minterms (SoM) form, $F$ can be obtained with \eqref{eq:vec_to_bool} from the frozen indices $\mathcal{F}$ as
\begin{align}
    F = \sum_{i \in \mathcal{F}} \ \ \prod_{\substack{0 \leq k \leq m-1 \\ \rho_k(i) = 1}}X_k \prod_{\substack{0 \leq l \leq m- 1 \\ \rho_l(i) = 0}}X_l'. \label{eq:F_sum_minterms}
\end{align}

In the next section, we relate the algebraic structure of $F$ to properties of the polar code $\mathscr{C}_F$.


\section{Algebraic Results}\label{sec:alg_results}

\subsection{Logical \textsc{or} and \textsc{and}}

If $F = G + H$, where $G,H \in \mathcal{B}_m$, then $\mathscr{C}_F = \mathscr{C}_G \cap \mathscr{C}_H$ by Proposition \ref{prop:Z_C}. Thus, we can express $F$ as a sum of terms $F_i$ and interpret each $F_i$ as a separate condition that the code $\mathscr{C}_F$ must satisfy:
\begin{equation}
    F = F_0 + \cdots + F_{s-1} .\label{eq:sum_Fi}
\end{equation}

If $F = GH$, then $Z[\mathscr{C}_F]=Z[\mathscr{C}_G] Z[\mathscr{C}_H]$ by definition. That is, $\mathscr{C}_F$ only satisfies parity conditions satisfied by both $\mathscr{C}_G$ and $\mathscr{C}_H$. As an application of \textsc{and}, consider the special case $F=G(X_0, \ldots, X_{p-1})H$ where $H =\prod_{k=p}^{m-1}X_k$. Given $\mathscr{C} \subseteq \mathbb{F}_2^n$, we define the reduction $\tilde{\mathscr{C}} \backslash H \subseteq \mathcal{R}_p$ of $\tilde{\mathscr{C}}$ by $H$ as
\begin{align*}
    \tilde{\mathscr{C}} \backslash H = \{ \tilde{c}(x_0, \ldots, x_{p-1}, 1, \ldots, 1) \mid \tilde{c} \in \tilde{\mathscr{C}}\},
\end{align*}
since $H$ being \textsc{true} implies that any parity check condition will substitute 1 for inputs $x_p, \ldots, x_{m-1}$ of codeword polynomials. Letting $q=2^p$, the resulting set of codeword vectors is $\mathscr{C}\backslash H \subseteq \mathbb{F}_2^q$, given by:
\begin{equation}
    \mathscr{C} \backslash H = \Big\{ \bigoplus\nolimits_{j=0}^{n/q - 1}\mathbf{c}[jq:(j+1)q - 1] \Bigm| \mathbf{c} \in \mathscr{C}\Big\}. \label{eq:C_reduce_H}
\end{equation}
Then $Z[\mathscr{C}_F \backslash H] = G$, so the condition $F$ on $\mathscr{C}_F \subseteq \mathbb{F}_2^n$ is equivalent to the condition $G$ on shorter codewords in $\mathbb{F}_2^q$.

\subsection{Dual Codes}

The dual of $\mathscr{C} \subseteq \mathbb{F}_2^n$ is
$\mathscr{C}^\perp = \{\mathbf{v} \in \mathbb{F}_2^n \mid \mathbf{v}\cdot\mathbf{c} = 0 \;\forall \mathbf{c} \in \mathscr{C}\}$.
Using the monomial framework described in Section \ref{sec:eval_codes}, it is shown in \cite{bardet2016algebraic} that, for a polar code $\mathscr{C}$ with frozen vector $\mathbf{f}$ satisfying universal partial ordering (UPO) \cite{bioglio2023group}, $\mathscr{C}^\perp$ is also a polar code and has the frozen set $\mathbf{f}^d\in\mathbb{F}_2^n$, given by
\begin{equation}
    \mathbf{f}^d[i] = 1 - \mathbf{f}[n-1-i]. \label{eq:f_reverse}
\end{equation}

In Boolean algebra, the dual operation interchanges the role of \textsc{or} and \textsc{and}. The dual of a function  $F \in \mathcal{B}_m$ is denoted by $F^d$ and given by $F^d(X_0, \ldots, X_{m-1}) = F(X_0',\ldots,X_{m-1}')'$. For example, $(\sum_kX_k)^d = \prod_kX_k$. Since reversing a truth table corresponds to negating its inputs, \eqref{eq:f_reverse} corresponds to the Boolean dual of the function $F$ associated with $\mathbf{f}$. As such, for UPO frozen sets, dual codes have dual Boolean functions:
\begin{equation}
    \mathscr{C}_F^\perp = \mathscr{C}_{F^d}. \label{eq:dual_F}
\end{equation}

\subsection{Node Mergers}

We can interpret the Boolean function $F(X_0,\ldots, X_{m-1})$ for a frozen set as a binary tree, as pictured in Figure \ref{fig:binary_tree_full}. The $m$ non-leaf levels are associated with the Boolean variables $X_k$, based on which bit position of channel indices branches at that level. For example, the most significant bit variable $X_{m-1}$ is associated with the top tree layer. Setting $X_k = 1$ selects a left subtree, while $X_k=0$ selects the right subtree.

A node merger of two nodes with frozen sets $\mathbf{g},\mathbf{h}$ of length $n/2$ is the code with concatenated frozen set $\mathbf{f} = (\mathbf{g}, \mathbf{h})$. If $\mathbf{g}, \mathbf{h}$ have Boolean functions $G(X_0, \ldots, X_{m-2})$ and $H(X_0, \ldots, X_{m-2})$, respectively, then the resulting frozen set is $X_{m-1}G+X_{m-1}'H$. Moreover, polar code construction requires that $\mathbf{g}$ be frozen where $\mathbf{h}$ is, so $G+H=G$, and
\begin{equation}
    F = X_{m-1}G(X_0, \ldots, X_{m-2})+H(X_0, \ldots, X_{m-2}). \label{eq:frozen_set_concat}
\end{equation}

\subsection{Left and Right Padding} \label{sec:padding}

We can extend a frozen set $\mathbf{g}$ of size $q=2^p$ to block size $n=2^m>q$ by left padding with frozen bits or right padding with information bits. For right padding to block size $n=2q$, applying \eqref{eq:frozen_set_concat} with $H=0$, which represents entirely unfrozen bits, yields $F=X_{m-1}G$. By induction, the general right-padding equation is
\begin{equation}
    F = G(X_0, \ldots, X_{p-1})\prod_{k=p}^{m-1}X_k. \label{eq:right_padding}
\end{equation}
This matches the reduction operation described in \eqref{eq:C_reduce_H}. Thus, a codeword can be divided into $n/q$ length-$q$ components whose element-wise XOR satisfies $G$.

Similarly, for left padding with frozen bits and $n=2q$, $F=X_{m-1}+G$. By induction, for general $n$ we have
\begin{equation}
    F = G(X_0, \ldots, X_{p-1}) + \sum_{k=p}^{m-1}X_k. \label{eq:left_padding}
\end{equation}
Since all bits except for the last $q$ are frozen in $\mathbf{f}$, the resulting code consists of $\mathscr{C}_G$ concatenated with an inner repetition code. Thus, each codeword is made up of $n/q$ copies of a length-$q$ component satisfying $G$.


\section{Boolean Method With Existing Nodes} \label{sec:existing_nodes}

\begin{table}[t]
\caption{Boolean Equations for Previously Published Node Types}
\centering
\renewcommand{\arraystretch}{1.6} 
\setlength{\tabcolsep}{4.5pt}      
\begin{tabular}{|c|c|c|c|}
\hline
\textbf{Node} & \textbf{Boolean Function} & \textbf{Dual} & \textbf{Boolean Function} \\
\hline
R0 & $1$ & R1 & $0$ \\
\hline
Rep & $\sum_{k=0}^{m-1} X_k$ & SPC & $\prod_{k=0}^{m-1} X_k$ \\
\hline
Type I & $\sum_{k=1}^{m-1}X_k$ & Type III & $\prod_{k=1}^{m-1} X_k$ \\
\hline
Type II & $X_0X_1 + \sum_{k=2}^{m-1}X_k$ & Type IV & $(X_0+X_1)\prod_{k=2}^{m-1} X_k$ \\
\hline
Type V & \multicolumn{3}{c|}{$X_0X_1 + X_0X_2 + X_1X_2 + \sum_{k=3}^{m-1}X_k$} \\
\hline
Rep-SPC & \multicolumn{3}{c|}{$ X_{m-1} (\sum_{k=0}^{m-2} X_k )+ \prod_{k=0}^{m-2} X_k$} \\
\hline
G-Rep & \multicolumn{3}{c|}{$G(X_0, \ldots, X_{p-1}) + \sum_{k=p}^{m-1} X_k$} \\
\hline
EG-PC & \multicolumn{3}{c|}{$\prod_{k=p}^{m-1}X_k \text{ (G-PC)} \qquad\text{or}\qquad \prod_{k=p}^{m-1}X_k\sum_{l=0}^{p-1}X_l$} \\
\hline
\end{tabular}
\label{tab: existing nodes}
\end{table}

We now give an overview of node types from existing literature, describing them in terms of the Boolean method. The Boolean formulas for nodes are tabulated in Table \ref{tab: existing nodes}, grouping codes with their duals using \eqref{eq:dual_F}. Note that the survey of nodes in this section is not exhaustive; in particular, many node mergers have also been envisaged, such as in \cite{ercan2019operation}.

\subsection{Rate Zero and Rate One}

The rate-zero (R0) and rate-one (R1) nodes were the first published simplified nodes, occurring when bit positions are either all frozen or unfrozen, respectively \cite{alamdar2011simplified}. The R1 code consists of all possible vectors in $\mathbb{F}_2^n$, while R0 contains only the all-zeros codeword. Since the R0 node has all bit positions frozen, $\mathbf{f} = \mathbf{1}$, it corresponds to the constant \textsc{true} function: $F_{\text{R0}} = 1$. Conversely, the R1 node has $\mathbf{f} = \mathbf{0}$, corresponding to \textsc{false}: $F_{\text{R1}} = 0$.

\subsection{Repetition, SPC, and Repetition-SPC}

The Rep and SPC nodes were proposed in \cite{sarkis2014fast}, occurring when only the last bit is unfrozen or first bit is frozen, respectively. For an SPC node, it follows from \eqref{eq:F_sum_minterms} that
\begin{align}
    F_{\text{SPC}}=X_0\cdots X_{m-1} \label{eq:F_SPC}
\end{align}
since only the first minterm is kept. For a Rep node, we can consider the Boolean function for the information set $\mathbf{a}=\mathbf{1}-\mathbf{f}$, which consists of only the last minterm: $A_{\text{Rep}}=X_0'\cdots X_{m-1}'$. Then
\begin{align}
    F_{\text{Rep}}=A_{\text{Rep}}'=X_0 + \cdots + X_{m-1}. \label{eq:F_Rep}
\end{align}
The same result is obtained by observing that the frozen sets for Rep and SPC nodes are related by \eqref{eq:f_reverse}, so they are dual codes with $F_{\text{Rep}}=F_{\text{SPC}}^d$.

The repetition-SPC (Rep-SPC) node was also introduced in \cite{sarkis2014fast} and is a node merger of Rep and SPC nodes. It is decoded by simultaneously decoding the left and right children, conditioning the SPC node output on both possible Rep outputs before selecting the correct one. The Boolean equation is obtained from \eqref{eq:frozen_set_concat}. For the $n=8$ case, it equals 
\begin{equation}
    F_{\text{Rep-SPC},8} = X_0X_1 + X_0X_2 + X_1X_2. \label{eq:F_Rep-SPC8}
\end{equation}

\subsection{Types I-V}

The Type I-V nodes were first introduced in \cite{hanif2017fast}. Types I and II are left-padded nodes which freeze all but the last two and last three bits, respectively. Their Boolean equations can be derived with \eqref{eq:left_padding}. Types III and IV are right-padded nodes which freeze only the first two and first three bits, respectively \eqref{eq:right_padding}. They are also the respective duals of Types I and II.

The Type V node is a left-padded node with all bits unfrozen except the last three and fifth-to-last bits. As an example, we derive its equation here. For $n=8$, it is identical to the Rep-SPC node, with equation given by \eqref{eq:F_Rep-SPC8}. Alternatively, for $n=8$, the frozen set is $\mathcal{F}=\{0, 1, 2, 4\}$, so using SoM \eqref{eq:F_sum_minterms} yields
\begin{align*}
    F_{\text{Type-V},8} = X_0X_1X_2 + X_0'X_1X_2 + X_0X_1'X_2 + X_0X_1X_2',
\end{align*}
which simplifies to \eqref{eq:F_Rep-SPC8}. Then by left padding \eqref{eq:left_padding}, the general version is $F_{\text{Type-V}} = F_{\text{Rep-SPC},8} + \sum_{k=3}^{m-1}X_k$. As detailed in Section \ref{sec:padding}, the resulting code is a block size-8 Rep-SPC code concatenated with an inner repetition code.

\subsection{Other Nodes}

The generalized parity check (G-PC) and generalized repetition (G-Rep) codes were described in \cite{condo2018generalized}. A G-Rep node consists of an arbitrary-rate node $G$ of size $2^p$ left padded as in \eqref{eq:left_padding}. G-PC nodes consist of a size-$2^p$ R0 node right-padded to block size $n$, and were further generalized to extended G-PC (EG-PC) codes where the base node may be an R0 or a Rep node \cite{zheng2021threshold}. Both cases may be derived from \eqref{eq:right_padding}.

More general node types including sequence repetition (SR) \cite{zheng2021threshold} and SR1/SPC \cite{lu2023fast} nodes have also been developed. These classes describe many specific node types, but require more involved decoders. While we do not derive their equations here, they can also be expressed with the Boolean framework.


\section{New Nodes}\label{sec:new_nodes}

In this section, we demonstrate the Boolean method by proposing three nodes for simplified SC decoding. We term these the Type A, Type B, and Type C nodes. The nodes were identified by generating block size-16 frozen sets and left padding \eqref{eq:left_padding} or right padding \eqref{eq:right_padding} them to arbitrary block sizes, while excluding nodes that already fall under existing simple types. Then, we selected the frozen sets that commonly appeared within larger polar code constructions, as quantified in Section \ref{sec:numerical_results}. We apply the Boolean method to each node in order to obtain a replacement for the SC decoder. When analyzing nodes, we use \eqref{eq:sum_Fi} as a central tool, where the \textsc{or} of multiple expressions is interpreted as a list of node conditions.

We note that the literature on polar equivalent nodes has produced general classes of nodes that encompass a wide array of specific node types. For instance, left-padded nodes like Type A nodes are in the SR class of nodes, while right-padded nodes like Type B and C nodes fall under the SR1/SPC class. In particular, Type A nodes comprise a $(\text{Rep}, \text{Rep-SPC})$ merger source node with an all-R0 SR sequence, while Type B nodes are new $(\text{Rep-SPC}, \text{SPC})$ mergers with all-R1 SR1/SPC sequences. A Type C node is a Rep-SPC node with an all-R1 SR1/SPC sequence. Identifying specific frozen sets within the broader classes of nodes allows us to optimize decoding for particular constructions. Moreover, the three nodes presented here exemplify the utility of the Boolean method for creating and analyzing equivalent decoders. Performance and complexity are discussed in Section \ref{sec:numerical_results}.

\subsection{Type A Node}

The Type A node is defined for block sizes $n\geq 16$ and has information set $\mathcal{A} = \{n - 9, n-5,n-3, n-2, n-1\}$. Using \eqref{eq:F_sum_minterms}, the Boolean equation for a block size-16 Type A node is $\sum_{\substack{0\leq k,l\leq 3\\k\neq l}}X_kX_l$, which we write as
\begin{align*}
    F_{\text{A},16}= \underbrace{X_3(X_0+X_1+X_2)}_{(\text{b})} + \underbrace{X_0X_1+X_0X_2+X_1X_2}_{(\text{c})}.
\end{align*}
By left-padding \eqref{eq:left_padding}, a block size-$n$ Type A node has equation
\begin{align}
    F_{\text{A}} = F_{\text{A},16}(X_0, X_1, X_2, X_3) + \underbrace{\sum_{k=4}^{m-1}X_k}_{(\text{a})}. \label{eq:F_A}
\end{align}

Based on the terms (a), (b), and (c) of \eqref{eq:F_A}, a Type A node satisfies the following conditions:

\begin{enumerate}[label=(\alph*), nosep, leftmargin=*]
    \item The codeword $\mathbf{c}$ of length $n$ consists of $n/16$ copies of its first 16 entries $\mathbf{c}'$: $\mathbf{c}=(\mathbf{c}',\ldots, \mathbf{c}')$, by \eqref{eq:left_padding}.
    \item $\mathbf{c}'$ may be split into two length-8 components whose XOR is a repetition code \eqref{eq:F_Rep}, by \eqref{eq:right_padding}. That is, $\mathbf{c}'=(\mathbf{c}'',\mathbf{c}'' \oplus z)$ for a fixed parity bit $z \in \mathbb{F}_2$.
    \item $\mathbf{c}''$ is a Rep-SPC node of size 8, by \eqref{eq:F_Rep-SPC8}.
\end{enumerate}

Based on these conditions, a decoder for Type A node first sums LLRs whose indices are separated by multiples of 16 to get LLRs $\boldsymbol{\alpha}'$ for $\mathbf{c}'$. For $0 \leq i \leq 7$, the pair $\alpha'_i,\alpha'_{i+8}$ is used to estimate $z$, with the results combined as $\sum_{i=0}^7 \alpha'_i \checkop \alpha'_{i+8}$, which is hard-decided to an estimate $\hat{z}$. The two halves of $\boldsymbol{\alpha}'$ are combined as $\boldsymbol{\alpha}'' = \boldsymbol{\alpha}'[0:7] + (1-2\hat{z})\boldsymbol{\alpha}'[8:15]$ to obtain LLRs for $\mathbf{c}''$, which is decoded as a Rep-SPC node. Note decoding of $\mathbf{c}''$ may happen in parallel with the computation of $\hat{z}$ by conditioning on both possible values of $z$ before selecting the correct one.

\subsection{Type B Node}

\begin{figure}[t]
    \centering
    \include{bler_plot}
    \caption{BLER results comparing standard SC performance to simplified SC using the Type A, B, and C decoders. Three different message lengths $k$ are shown for block size 1024 bits, using the 5G NR polar reliability sequence. The numbers in parentheses indicate the number of simplified Type A, B, and C nodes for each rate and the maximum node size.}
    \label{fig:bler_plot}
\end{figure}

The Type B node is defined for block size $n\geq 16$ and has frozen set $\mathcal{F} = \{0, 1, 2, 4, 8\}$. By \eqref{eq:f_reverse}, it is the dual of Type A. The Boolean equation can then be found with \eqref{eq:F_sum_minterms}:
\begin{align*}
    F_{\text{B}} = \left[\smash{\underbrace{X_3(X_0X_1 + X_0X_2+X_1X_2)}_{(\text{b})}} + \smash{\underbrace{X_0X_1X_2}_{(\text{c})}}\right]\underbrace{\prod_{k=4}^{m-1}X_k}_{(\text{a})}.
\end{align*}

The Type B node satisfies the following conditions:
\begin{enumerate}[label=(\alph*), nosep, leftmargin=*]
    \item The codeword $\mathbf{c}$ consists of $n/16$ length-16 components $\mathbf{c} = (\mathbf{c}'_0,\ldots, \mathbf{c}'_{n/16-1})$ whose element-wise XOR $\mathbf{c}' = \bigoplus_{j=0}^{n/16-1}\mathbf{c}'_j$ satisfies conditions (b) and (c), by \eqref{eq:right_padding}.
    \item The left child of $\mathbf{c}'$ is a size-8 Rep-SPC \eqref{eq:F_Rep-SPC8}, by \eqref{eq:frozen_set_concat}.
    \item The right child of $\mathbf{c}'$ is a size-8 SPC node \eqref{eq:F_SPC}.
\end{enumerate}

Based on these conditions, we can decode Type B by first using the check operation to obtain LLRs $\boldsymbol{\alpha}'$ for $\mathbf{c}'$: for ${0 \leq i \leq 15}$, $\alpha'_i = \mathop{\boxplus}_{j=0}^{n/16-1}\alpha_{i+16j}$. We then decode $\mathbf{c}'$ by merging the decoders for its left and right children. Specifically, we use $\boldsymbol{\alpha}'$ to decode the left child of $\mathbf{c}'$ as a length-8 Rep-SPC node. Simultaneously, we decode the right child as a length-8 SPC node under all 16 possible outputs for the left child, selecting the correct one once the left output is available. Finally, we use our estimate for $\mathbf{c}'$ to decode each of the 16 interleaved codeword components as SPCs, flipping the least reliable bit if $\bigoplus_{j=0}^{n/16-1}h(\alpha_{i+16j}) \neq c'_i$ for $0\leq i \leq 15$.

\subsection{Type C Node}

The Type C node is defined for block sizes $n \geq 8$ and has frozen set $\mathcal{F} =\{0, 1, 2, 4\}$. It is the dual of the Type V node. Simplifying the result of \eqref{eq:F_sum_minterms}, its Boolean equation is
\begin{align*}
F_{\text{C}} = \underbrace{(X_0X_1 + X_0X_2+X_1X_2)}_{(\text{b})}\underbrace{\prod_{k=3}^{m-1}X_k}_{(\text{a})}.
\end{align*}

A codeword $\mathbf{c}$ for a Type C node satisfies:
\begin{enumerate}[label=(\alph*), nosep, leftmargin=*]
    \item $\mathbf{c}$ consists of $n/8$ concatenated length-8 components whose element-wise XOR $\mathbf{c}'$ satisfies (b), by \eqref{eq:right_padding}.
    \item $\mathbf{c}'$ is a Rep-SPC node of size 8, by \eqref{eq:F_Rep-SPC8}.
\end{enumerate}

Therefore, we can decode Type C nodes by first computing an LLR vector $\boldsymbol{\alpha}'$ for $\mathbf{c}'$ as $\alpha'_i = \mathop{\boxplus}_{j=0}^{n/8-1}\alpha_{i+8j}$ for $0 \leq i \leq 7$. We then use a Rep-SPC decoder with $\boldsymbol{\alpha}'$ to obtain $\mathbf{c}'$. Finally, the estimate for $\mathbf{c}'$ is used to decode each of the 8 interleaved codeword components as SPCs, as described for Type B.


\section{Numerical Results}\label{sec:numerical_results}

\begin{table}[t]
\caption{Simplified Node Counts and Maximum Size in Frozen Sets, Accumulated Across 128 $k$ Values}
\centering
\renewcommand{\arraystretch}{1.2} 
\setlength{\tabcolsep}{4.5pt}      
\begin{tabular}{|l|l|l|l|l|l|l|}
\hline
\multicolumn{1}{|c|}{$\bm{n}$} & \multicolumn{3}{c|}{\textbf{1024}} & \multicolumn{3}{c|}{\textbf{4096}} \\
\hline
\multicolumn{1}{|c|}{\textbf{$\boldsymbol{r_{\text{center}}}$}} & \multicolumn{1}{c|}{\textbf{1/4}} & \multicolumn{1}{c|}{\textbf{1/2}} & \multicolumn{1}{c|}{\textbf{3/4}} & \multicolumn{1}{c|}{\textbf{1/4}} & \multicolumn{1}{c|}{\textbf{1/2}} & \multicolumn{1}{c|}{\textbf{3/4}} \\
\hline
R0 & 23, 256 & 23, 64 & 13, 32 & 62, 512 & 60, 256 & 36, 128 \\
\hline
SPC & 20, 64 & 29, 128 & 32, 256 & 35, 64 & 48, 128 & 48, 256 \\
\hline
Type V & 23, 128 & 25, 64 & 26, 64 & 36, 128 & 38, 512 & 36, 256 \\
\hline
Type A & 13, 128 & 11, 64 & 10, 32 & 16, 1024 & 16, 512 & 12, 256 \\
\hline
Type B & 12, 32 & 18, 64 & 20, 256 & 17, 256 & 21, 512 & 23, 1024 \\
\hline
Type C & 31, 32 & 34, 64 & 35, 256 & 43, 256 & 47, 512 & 44, 64 \\
\hline
\end{tabular}
\label{tab:node_counts}
\end{table}

We now analyze the performance and complexity of the proposed nodes. In Table \ref{tab:node_counts}, we count the appearances of Type A, B, and C nodes for different polar configurations. We use the 5G NR reliability sequence for block size $n=1024$ \cite{etsi_ts_138212_v19_4_0}, and a sequence for $n=4096$ constructed via Monte Carlo simulation of bit channel capacities over a range of SNRs. We choose these larger block sizes because the number of nodes found at a specific rate may be relatively small. For the same reason, we sum counts across 128 consecutive $k$ values to increase statistical significance, centered at rate $r_{\text{center}}$. To avoid duplicate counting, we only examine nodes at rate ${(k+1)/n}$ in the decoding tree whose frozen set differs from rate $k/n$. As a comparison, we include counts for R0, SPC, and Type V nodes of size at least 8. Generally, Types A-C are comparable to Types I-V in terms of frequency.

The performance of the proposed nodes in terms of block error rate (BLER) under additive white Gaussian noise relative to SC is pictured in Figure \ref{fig:bler_plot}. We use the 5G $n=1024$ configurations for three $k$ values, chosen to have large numbers of Type A-C nodes. For each $k$, we list the number of Type A-C nodes present and the maximum node length. As shown, the proposed nodes do not exhibit loss relative to SC.

The decoding latency of nodes is computed in Table \ref{tab:node_complexity} for block size $2^m$. We use the conventions in \cite{hanif2017fast} for computing latency and compare to Fast-SSC, which has R0, R1, Rep, SPC, and Rep-SPC nodes \cite{sarkis2014fast}. Real operations like arrays of sums and check operations take one clock cycle, while bit operations take none. Wagner decoding of SPCs, in which the least reliable bit is flipped, and Rep-SPC decoding are each assumed to take 1 clock cycle \cite{sarkis2014fast, hanif2017fast}. In general, decoding a left-child R0 node is instantaneous, so 1 cycle is required per level to obtain the right-child LLRs. However, a left-child R1 node needs 1 cycle to compute its input LLRs, for a total of 2 cycles per decoding level.

In contrast, all three proposed nodes have constant latency in $n$. When computing latency for Type A, which is left padded, block sizes $n>16$ have an additional first summation step, adding 1 clock cycle. For Types B and C, which are right padded, block sizes larger than the smallest ones have 2 additional cycles, for check operations at the start of decoding and SPC decoding at the end. We assume that the parallel operations on left and right children described in the decoding steps, such as the 16 right-child computations for Type B, happen simultaneously. Thus, the latency savings can be significant: for decoding isolated length-$256$ nodes of Type A, B, and C, the latency is reduced by 62.5\%, 66.7\%, and 72.7\%, respectively. For the $n=1024$ configurations shown in Figure \ref{fig:bler_plot} with $k = 249$, $536$, and $728$, the overall decoding latency is then reduced by 29.7\%, 30.2\%, and 30.8\%, respectively, relative to SC with only simplified R0 and R1 nodes.

Finally, as a measure of hardware usage, we provide counts of real operations for proposed decoders compared to SC in Table \ref{tab:node_real_ops}. This includes real additions, comparisons, and check operations. For each node, we consider sequential and parallel implementations, designed to minimize latency as described. Parallel implementations are optimized when possible; for instance, for the right-child SPC decode for Type B, each input LLR only needs to be computed twice, for the two possible values of the corresponding bit in the left Rep-SPC output.

\begin{table}[t]
\caption{Decoding Latency for Nodes, $m = \log_2 n$}
\centering
\renewcommand{\arraystretch}{1.3} 
\setlength{\tabcolsep}{4.5pt}      
\begin{tabular}{|l|l|l|l|}
\hline
\multicolumn{1}{|c|}{\textbf{Node}} & \multicolumn{1}{c|}{\textbf{Type A}} & \multicolumn{1}{c|}{\textbf{Type B}} & \multicolumn{1}{c|}{\textbf{Type C}} \\
\hline
Fast-SSC & $m$ & $2m-4$ & $2m-5$ \\
\hline
New node & $2$ or $3$ & $2$ or $4$ & $1$ or $3$ \\
\hline
\end{tabular}
\label{tab:node_complexity}
\end{table}

\begin{table}[t]
\caption{Real Operation Counts for Decoders at block size $n$, Sequential and Parallel Implementations}
\centering
\renewcommand{\arraystretch}{1.2} 
\setlength{\tabcolsep}{3.5pt}      
\begin{tabular}{|l|l|l|l|l|l|l|l|}
\hline
\multicolumn{1}{|c|}{\textbf{$\boldsymbol{n}$}} & \multicolumn{1}{c|}{\textbf{16}} & \multicolumn{1}{c|}{\textbf{32}} & \multicolumn{1}{c|}{\textbf{64}} & \multicolumn{1}{c|}{\textbf{128}} & \multicolumn{1}{c|}{\textbf{256}} & \multicolumn{1}{c|}{\textbf{512}} \\
\hline
SC & 64 & 160 & 384 & 896 & 2048 & 4608 \\
\hline
Type A & 37, 73 & 53, 89 & 85, 121 & 149, 185 & 277, 313 & 533, 569 \\
\hline
Type B & 37, 157 & 69, 189 & 133, 253 & 261, 381 & 517, 637 & 1029, 1149 \\
\hline
Type C & 30, 37 & 62, 69 & 126, 133 & 254, 261 & 510, 517 & 1022, 1029 \\
\hline
\end{tabular}
\label{tab:node_real_ops}
\end{table}


\section{Discussion and Future Work}

This work has introduced a novel polynomial formulation of polar codes, related to the existing interpretation of polar codes as evaluation codes. Using this new framework, we identify each polar code with a Boolean function. Because it captures many relevant properties of polar codes, the described algebraic approach is notably applicable to understanding simplified decoders.

In future work, we hope to study further properties of the Boolean method, including applications to ranking synthetic channels and finding code automorphisms. The technique can be used to construct new types of polar nodes algebraically, as demonstrated by Type A-C nodes. Finally, we plan to extend the decoders described in this work to SCL.


\appendix

\begin{IEEEproof}[Proof of Proposition \ref{prop:gen_check}]
Let $\mathbf{u}, \mathbf{v} \in \mathbb{F}_2^n$, $\mathbf{u}' = \mathbf{u}\mathbf{G}$, and $\mathbf{v}' = \mathbf{v}\mathbf{G}$. Since $\ev(\tilde{u}'\tilde{v}') = \ev(\tilde{u}') \odot \ev(\tilde{v}')$, and using that $\mathbf{G}$ is self-inverse, by \eqref{eq:G_is_eval} $\mathbf{u}\odot \mathbf{v}=\ev(\tilde{u}'\tilde{v}')$. Then by \eqref{eq:G_is_eval},
\begin{equation}
    \varphi((\mathbf{u}\odot\mathbf{v})\mathbf{G}) = \varphi(\ev(\tilde{u}'\tilde{v}')\mathbf{G}) = \tilde{u}'\tilde{v}'. \label{eq:G_poly_property}
\end{equation}

Now, to prove \ref{prop:g}, let $\mathbf{a} \in \mathbb{F}_2^n$ be the information set vector for a polar code $\mathscr{C}$. Then every codeword in $\mathscr{C}$ has the form $\mathbf{c} = \mathbf{u}\mathbf{G}$, where $\mathbf{u} = \mathbf{a} \odot \mathbf{v}$ for some $\mathbf{v} \in \mathbb{F}_2^n$. Letting $\mathbf{q} = \mathbf{v}\mathbf{G}$ and $\mathbf{g} = \mathbf{a}\mathbf{G}$, by \eqref{eq:G_poly_property} we have $\tilde{c} = \tilde{g}\tilde{q}$. Thus, every codeword polynomial is a multiple of $\tilde{g}$. Conversely, any multiple $\tilde{g}\tilde{q}$ of $\tilde{g}$ corresponds to the vector $(\mathbf{a} \odot (\mathbf{q}\mathbf{G}))\mathbf{G}$, which is a codeword.

Part \ref{prop:h} can be shown in a similar fashion, using that for any codeword $\mathbf{c} = \mathbf{u}\mathbf{G}$, $\mathbf{f} \odot \mathbf{u} = \mathbf{0}$ where $\mathbf{f} = \mathbf{1} - \mathbf{a}$.
\end{IEEEproof}

\begin{IEEEproof}[Proof of Proposition \ref{prop:Z_C}]
    For every codeword $\mathbf{c} \in \mathscr{C}$, $\mathbf{c} = (\mathbf{a} \odot \mathbf{v})\mathbf{G}$ for some $\mathbf{v} \in \mathbb{F}_2^n$, or $\mathbf{c}\mathbf{G} = \mathbf{a} \odot \mathbf{v}$. By \eqref{eq:G_is_eval}, $\ev(\tilde{c}) = \mathbf{a} \odot \mathbf{v}$. Since $\tilde{c}(\rho(i)) = \ev(\tilde{c})_i = a_iv_i$, $\tilde{c}(\rho(i))$ is only guaranteed to be 0 if $a_i=0$, or $i \in \mathcal{F}$.
\end{IEEEproof}

\bibliographystyle{IEEEtran}
\bibliography{bibliography}

\end{document}

%% file: binary_tree_full.tex
\begin{figure}[t]
    \centering
    \resizebox{0.8\columnwidth}{!}{
        \begin{tikzpicture}

        \draw (3.75, 0) -- (1.75, -0.75);
        \draw (3.75, 0) -- (5.75, -0.75);

        \draw[->] (3.29,-0.035) -- node[above, sloped, inner sep=1.5pt, font=\small] {$\boldsymbol{\alpha}$} (2.01,-0.515);
        \draw[<-] (3.49,-0.235) -- node[below, sloped, inner sep=1.5pt, font=\small] {$\boldsymbol{\beta}$} (2.21,-0.715);

        \draw (1.75, -0.75) -- (0.75, -1.5);
        \draw (1.75, -0.75) -- (2.75, -1.5);
        \draw (5.75, -0.75) -- (4.75, -1.5);
        \draw (5.75, -0.75) -- (6.75, -1.5);

        \draw[->] (1.47,-0.785) -- node[above, sloped, inner sep=1.5pt, font=\small] {$\boldsymbol{\alpha}^{\text{L}}$} (0.83,-1.265);
        \draw[<-] (1.67,-0.985) -- node[below, sloped, inner sep=1.5pt, font=\small] {$\boldsymbol{\beta}^{\text{L}}$} (1.03,-1.465);
        \draw[->] (1.83,-0.985) -- node[below, sloped, inner sep=1.5pt, font=\small] {$\boldsymbol{\alpha}^{\text{R}}$} (2.47,-1.465);
        \draw[<-] (2.03,-0.785) -- node[above, sloped, inner sep=1.5pt, font=\small] {$\boldsymbol{\beta}^{\text{R}}$} (2.67,-1.265);

        \draw (0.75, -1.5) -- (0.25, -2.25);
        \draw (0.75, -1.5) -- (1.25, -2.25);
        \draw (2.75, -1.5) -- (2.25, -2.25);
        \draw (2.75, -1.5) -- (3.25, -2.25);
        \draw (4.75, -1.5) -- (4.25, -2.25);
        \draw (4.75, -1.5) -- (5.25, -2.25);
        \draw (6.75, -1.5) -- (6.25, -2.25);
        \draw (6.75, -1.5) -- (7.25, -2.25);

        \draw (0.25, -2.25) -- (0, -3);
        \draw (0.25, -2.25) -- (0.5, -3);
        \draw (1.25, -2.25) -- (1, -3);
        \draw (1.25, -2.25) -- (1.5, -3);
        \draw (2.25, -2.25) -- (2, -3);
        \draw (2.25, -2.25) -- (2.5, -3);
        \draw (3.25, -2.25) -- (3, -3);
        \draw (3.25, -2.25) -- (3.5, -3);
        \draw (4.25, -2.25) -- (4, -3);
        \draw (4.25, -2.25) -- (4.5, -3);
        \draw (5.25, -2.25) -- (5, -3);
        \draw (5.25, -2.25) -- (5.5, -3);
        \draw (6.25, -2.25) -- (6, -3);
        \draw (6.25, -2.25) -- (6.5, -3);
        \draw (7.25, -2.25) -- (7, -3);
        \draw (7.25, -2.25) -- (7.5, -3);

        \draw[fill=darkgray] (0, -3) +(-0.16, -0.16) rectangle ++(0.16, 0.16);
        \draw[fill=darkgray] (0.5, -3) +(-0.16, -0.16) rectangle ++(0.16, 0.16);
        \draw[fill=darkgray] (1, -3) +(-0.16, -0.16) rectangle ++(0.16, 0.16);
        \draw[fill=white] (1.5, -3) +(-0.16, -0.16) rectangle ++(0.16, 0.16);
        \draw[fill=darkgray] (2, -3) +(-0.16, -0.16) rectangle ++(0.16, 0.16);
        \draw[fill=white] (2.5, -3) +(-0.16, -0.16) rectangle ++(0.16, 0.16);
        \draw[fill=darkgray] (3, -3) +(-0.16, -0.16) rectangle ++(0.16, 0.16);
        \draw[fill=white] (3.5, -3) +(-0.16, -0.16) rectangle ++(0.16, 0.16);
        \draw[fill=darkgray] (4, -3) +(-0.16, -0.16) rectangle ++(0.16, 0.16);
        \draw[fill=darkgray] (4.5, -3) +(-0.16, -0.16) rectangle ++(0.16, 0.16);
        \draw[fill=darkgray] (5, -3) +(-0.16, -0.16) rectangle ++(0.16, 0.16);
        \draw[fill=white] (5.5, -3) +(-0.16, -0.16) rectangle ++(0.16, 0.16);
        \draw[fill=white] (6, -3) +(-0.16, -0.16) rectangle ++(0.16, 0.16);
        \draw[fill=white] (6.5, -3) +(-0.16, -0.16) rectangle ++(0.16, 0.16);
        \draw[fill=white] (7, -3) +(-0.16, -0.16) rectangle ++(0.16, 0.16);
        \draw[fill=white] (7.5, -3) +(-0.16, -0.16) rectangle ++(0.16, 0.16);

        \draw[fill=white] (3.75, 0) circle [radius=0.13];

        \draw[fill=white] (1.75, -0.75) circle [radius=0.13];
        \draw[fill=white] (5.75, -0.75) circle [radius=0.13];

        \draw[fill=white] (0.75, -1.5) circle [radius=0.13];
        \draw[fill=white] (2.75, -1.5) circle [radius=0.13];
        \draw[fill=white] (4.75, -1.5) circle [radius=0.13];
        \draw[fill=white] (6.75, -1.5) circle [radius=0.13];

        \draw[fill=white] (0.25, -2.25) circle [radius=0.13];
        \draw[fill=white] (1.25, -2.25) circle [radius=0.13];
        \draw[fill=white] (2.25, -2.25) circle [radius=0.13];
        \draw[fill=white] (3.25, -2.25) circle [radius=0.13];
        \draw[fill=white] (4.25, -2.25) circle [radius=0.13];
        \draw[fill=white] (5.25, -2.25) circle [radius=0.13];
        \draw[fill=white] (6.25, -2.25) circle [radius=0.13];
        \draw[fill=white] (7.25, -2.25) circle [radius=0.13];

        \node at (-0.75, -0.375) {\large $X_{m-1}$};
        \node at (-0.75, -1.125) {\large $\vdots$};
        \node at (-0.75, -1.875) {\large $X_1$};
        \node at (-0.75, -2.625) {\large $X_0$};

        \end{tikzpicture}
    } 
    \caption{Binary tree for a block size $n=16$ polar code. The leaf nodes at the bottom are either frozen (\textit{gray}) or unfrozen (\textit{white}). The Boolean variable corresponding to each level is shown on the left.}
    \label{fig:binary_tree_full}
\end{figure}

%% file: bler_plot.tex
\begin{tikzpicture}
\begin{axis}[
    scale = 0.7,
    xshift=2cm,
    xlabel={\scriptsize{$E_b/N_0$ (dB)}},
    ylabel={\scriptsize{BLER}},
    xmin=0, xmax=5,
    ymin=1e-4, ymax=1.5,
    ymode=log,
    mark repeat={1.5},
    grid=both,
    grid style={line width=0.2pt, draw=gray!30},
    major grid style={line width=0.4pt, draw=gray!60},
    width=10cm,
    height=8cm,
    mark size=1.3pt,
    legend style={font=\scriptsize,anchor=center, at={(0.4,-0.4)},legend columns=2}
]

\addplot[
    color=violet,
    mark=o,
    mark options = solid,
    solid,%
    semithick,
] coordinates {
    (0, {0.8054})
    (0.25, {0.6702})
    (0.5, {0.5206})
    (0.75, {0.3734})
    (1, {0.2332})
    (1.25, {0.1424})
    (1.5, {0.0758})
    (1.75, {0.03779184804115552})
    (2, {0.01699298115995567})
    (2.25, {0.007197009398036544})
    (2.5, {0.002677724047543725})
    (2.75, {0.0009147206596671619})
    (3, {0.0003210168513529438})
    (3.25, {0.0001236228259705573})
    (3.5, {3.8582920207371386e-5})
    (3.75, {9.448878418131768e-6})
};
\addlegendentry{$k = 249$, SC}

\addplot[
    color=cyan,
    mark=o,
    mark options = solid,
    solid,%
    semithick,
] coordinates {
    (0, {0.7888})
    (0.25, {0.6602})
    (0.5, {0.539})
    (0.75, {0.3668})
    (1, {0.2358})
    (1.25, {0.1462})
    (1.5, {0.0754})
    (1.75, {0.036196650459211235})
    (2, {0.01650860554970144})
    (2.25, {0.006432899686970506})
    (2.5, {0.0025001715804025765})
    (2.75, {0.0009876711395681492})
    (3, {0.00032789948152646083})
    (3.25, {0.0001307094847841561})
    (3.5, {2.8346635254395303e-5})
    (3.75, {1.1023691487820396e-5})
    (4, {5.511845743910198e-6}) 
};
\addlegendentry{$k = 249$, Simplified (8, 128)}

\addplot[
    color=violet,
    mark=triangle,
    mark options = solid,
    solid,%
    semithick,
] coordinates {
    (0, {0.9994})
    (0.25, {0.9954})
    (0.5, {0.9762})
    (0.75, {0.9176})
    (1, {0.7998})
    (1.25, {0.632})
    (1.5, {0.423})
    (1.75, {0.246})
    (2, {0.1162})
    (2.25, {0.0522})
    (2.5, {0.01935001069061364})
    (2.75, {0.005793557988731796})
    (3, {0.0017378701791737742})
    (3.25, {0.0006122685082184589})
    (3.5, {0.00020000677989084377})
    (3.75, {4.5764263195362556e-5})
    (4, {1.6949727109393538e-5})
};
\addlegendentry{$k = 536$, SC}

\addplot[
    color=cyan,
    mark=triangle,
    mark options = solid,
    solid,%
    semithick,
] coordinates {
    (0, {0.9992})
    (0.25, {0.9936})
    (0.5, {0.977})
    (0.75, {0.9208})
    (1, {0.8074})
    (1.25, {0.6316})
    (1.5, {0.4208})
    (1.75, {0.2328})
    (2, {0.1158})
    (2.25, {0.0496})
    (2.5, {0.018267651888341542})
    (2.75, {0.006132879045996593})
    (3, {0.0018408959964025238})
    (3.25, {0.0005891245790025124})
    (3.5, {0.00021695650700023729})
    (3.75, {7.288382657039222e-5})
    (4, {2.5424590664090307e-5})
    (4.25, {8.474863554696769e-6})
};
\addlegendentry{$k = 536$, Simplified (11, 64)}

\addplot[
    color=violet,
    mark=square,
    mark options = solid,
    solid,%
    semithick,
] coordinates {
    (0, {1})
    (0.25, {1})
    (0.5, {1})
    (0.75, {1})
    (1, {0.9984})
    (1.25, {0.9926})
    (1.5, {0.9666})
    (1.75, {0.8866})
    (2, {0.7374})
    (2.25, {0.5214})
    (2.5, {0.3098})
    (2.75, {0.1458})
    (3, {0.0626})
    (3.25, {0.023549201009251473})
    (3.5, {0.007476310527688429})
    (3.75, {0.002347086111025775})
    (4, {0.0007919333302638243})
    (4.25, {0.0003199963165891616})
    (4.5, {9.438740273493255e-5})
    (4.75, {4.374050370643215e-5})
    (5, {9.20852709609098e-6})
};
\addlegendentry{$k = 728$, SC}

\addplot[
    color=cyan,
    mark=square,
    mark options = solid,
    solid,%
    semithick,
] coordinates {
    (0, {1})
    (0.25, {1})
    (0.5, {1})
    (0.75, {1})
    (1, {0.9984})
    (1.25, {0.9928})
    (1.5, {0.9686})
    (1.75, {0.8986})
    (2, {0.7426})
    (2.25, {0.536})
    (2.5, {0.3156})
    (2.75, {0.1578})
    (3, {0.0646})
    (3.25, {0.021759152659451993})
    (3.5, {0.007227792026113313})
    (3.75, {0.0025275827482447344})
    (4, {0.000812652516230029})
    (4.25, {0.00025783875869054743})
    (4.5, {0.00010129379805700078})
    (4.75, {5.064689902850039e-5})
    (5, {1.6114922418159215e-5})
};
\addlegendentry{$k = 728$, Simplified (9, 256)}

\end{axis}

\end{tikzpicture}

\vspace{-3em}